\documentclass[11pt,a4paper]{article}
\usepackage[a4paper,margin=24mm]{geometry}
\usepackage{amsmath,amssymb,graphicx}
\usepackage[unicode,hidelinks]{hyperref}
\hypersetup{
  pdftitle={Task-adaptive physical reservoir computing through collective-mode selection in skyrmion spring oscillator},
  pdfauthor={Shizhu Qiao, Liang Wang, Le Yang, Wenjia Yang, Yufeng Tian, Lihui Bai, Shishen Yan},
  pdfkeywords={physical reservoir computing, task adaptation, collective mode, skyrmion spring oscillator}
}
\makeatletter
\long\def\@makecaption#1#2{%
  \vskip\abovecaptionskip
  {\noindent\textbf{#1.}\enspace #2\par}%
  \vskip\belowcaptionskip}
\makeatother
\begin{document}

\begin{center}
{\Large\bfseries
Task-adaptive physical reservoir computing\\
through collective-mode selection in\\
skyrmion spring oscillator\par}
\vspace{1.0em}
Shizhu Qiao\textsuperscript{1,*}, Liang Wang\textsuperscript{1}, Le Yang\textsuperscript{1}, Wenjia Yang\textsuperscript{1},\\[2pt]
Yufeng Tian\textsuperscript{2}, Lihui Bai\textsuperscript{2}, Shishen Yan\textsuperscript{2,\textdagger{}}\par
\vspace{0.65em}
{\small
\textsuperscript{1}Department of Physics and Electronic Engineering, Jinzhong University, Jinzhong 030619, China.\\
\textsuperscript{2}School of Physics, State Key Laboratory of Crystal Materials,\\
Shandong University, Jinan 250100, China.\par}
\vspace{0.35em}
{\small\textsuperscript{*}\href{mailto:qiaosz@jzxy.edu.cn}{qiaosz@jzxy.edu.cn}\quad
\textsuperscript{\textdagger{}}\href{mailto:shishenyan@sdu.edu.cn}{shishenyan@sdu.edu.cn}\par}
\end{center}

\begin{abstract}

Physical reservoir computing uses dynamical responses to process temporal signals, but the useful balance of nonlinear transformation and memory depends on the task. Here we investigate collective-motion selection as a route to task-adaptive computing in a synthetic-antiferromagnetic skyrmion spring oscillator. We compare three classes of collective motion: large- and small-amplitude translational oscillation branches, and breathing with an approximately stationary center. Large-amplitude oscillation samples the strongly nonlinear skyrmion--boundary force and gives the most accurate periodic waveform transformation, whereas breathing gives lower Mackey--Glass forecasting errors. At 300 K, temporal averaging supports waveform conversion with a testing mean squared error below 1.1 \ensuremath{\times} 10\textsuperscript{-3}. For breathing-mode forecasting, averaging the magnetization states from 128 independent thermal realizations yields a testing mean squared error of 6.176 \ensuremath{\times} 10\textsuperscript{-3} at a horizon of two Mackey--Glass time units. These results link distinct collective motions to task-dependent computational behavior and provide a physical basis for selecting operating modes in magnetic reservoirs.
\end{abstract}


\section{Introduction}

Reservoir computing transforms temporal inputs through the transient response of a recurrent dynamical system while training only a linear output map. By avoiding optimization of the recurrent weights, it reduces training to a convex optimization problem for the linear readout and naturally supports streaming signals [\hyperlink{ref1}{1}--\hyperlink{ref3}{3}]. Replacing the recurrent numerical layer with a material or device allows nonlinear transformation and fading memory to arise directly from physical dynamics [\hyperlink{ref4}{4}--\hyperlink{ref6}{6}]. This physical reservoir computing (PRC) strategy has been implemented in photonic [\hyperlink{ref7}{7}--\hyperlink{ref9}{9}], memristor [\hyperlink{ref10}{10}--\hyperlink{ref15}{15}], mechanical [\hyperlink{ref16}{16}], ferroelectric [\hyperlink{ref17}{17},\hyperlink{ref18}{18}] and magnetic platforms [\hyperlink{ref19}{19}--\hyperlink{ref26}{26}], with the prospect of compact temporal processing and reduced data movement. Magnetic media are especially attractive because spin textures and collective modes combine fast dynamics, nonlinear response, history dependence and electrical addressability within nanoscale structures [\hyperlink{ref4}{4},\hyperlink{ref21}{21},\hyperlink{ref27}{27}--\hyperlink{ref29}{29}]. The central challenge, however, is not merely to obtain these properties once, but to make their computationally useful balance adjustable after fabrication.

Lee et al. demonstrated task-adaptive PRC by using magnetic field and temperature to access different magnetic phases, matching their memory and nonlinear transformation properties to forecasting and waveform-conversion tasks [\hyperlink{ref24}{24}]. Complementary routes to computational reconfiguration have been demonstrated in magnetic metamaterials. Gartside et al. exploited macrospin--vortex microstates and spin-wave readout to obtain nonlinear fading-memory responses for signal transformation and chaotic time-series forecasting [\hyperlink{ref30}{30}]. Vidamour et al. showed that reconfiguring the input/output architecture around interconnected magnetic nanorings accesses different dynamical resources for tasks with distinct computational requirements [\hyperlink{ref31}{31}]. In spin-torque oscillators, the input drive can also be used to tune reservoir dynamics and computational capabilities. Akashi et al. numerically demonstrated that increasing the input strength can induce both order-to-chaos and chaos-to-order transitions, leading to pronounced changes in information-processing capacity [\hyperlink{ref32}{32}]. Li et al. further linked current-controlled vortex-core relaxation to task-dependent performance: slow, approximately linear relaxation at low currents favors chaotic time-series prediction, whereas faster, nonlinear relaxation at high currents favors handwritten-digit recognition [\hyperlink{ref33}{33}].

Despite those advances, a central question remains unexplored: can we deliberately select and compare concrete physical motion modes---and quantitatively link those modes to the reservoir's properties and downstream task accuracy? This question is urgent because physical motion mode selection directly determines device performance. Consider three illustrative cases. In long-haul optical fiber, the operating mode is the fundamental HE\textsubscript{11} mode: unlike higher-order modes, HE\textsubscript{11} does not cut off in the telecom windows and is far less susceptible to bend-induced radiation loss, enabling robust, low-loss transmission over great distances [\hyperlink{ref34}{34},\hyperlink{ref35}{35}]. In mode-locked frequency combs---coherent ensembles of equally spaced longitudinal modes with a carrier--envelope offset---the choice of which longitudinal modes are excited and retained directly sets the achievable bandwidth and pulse duration, noise, and even comb-line flatness and power-conversion efficiency [\hyperlink{ref36}{36}]. Likewise, in linear trapped-ion chains, two-qubit gates are mediated by collective axial or radial vibrational eigenmodes; selecting which eigenmode carries the interaction alters the Lamb--Dicke parameters, spectral crowding, and noise coupling, thereby impacting gate speed, fidelity, and scalability [\hyperlink{ref37}{37}].

More broadly, establishing an explicit mode-to-performance mapping provides a route to physics-grounded interpretability in PRC. Because motion modes are robust, discrete operating states with directly measurable signatures, a mode-resolved framework can attribute performance trends to concrete dynamical mechanisms rather than opaque parameter tuning [\hyperlink{ref4}{4}].

\begin{figure}[!htbp]
\centering
\includegraphics[width=\linewidth]{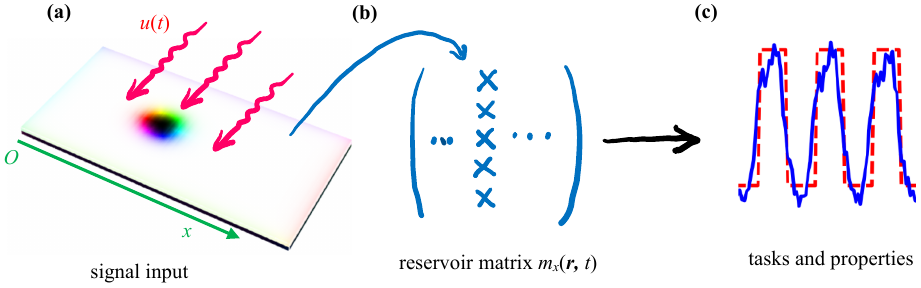}
\caption[]{Collective-motion selection for task-adaptive physical reservoir computing in a skyrmion spring oscillator. (a) A temporal input \textit{u}(\textit{t}) is encoded in an in-plane electric current or an out-of-plane magnetic field, accessing collective translation or breathing, respectively. (b) Spatially resolved \textit{m}\textsubscript{\textit{x}}\textit{ }states provide a common representation for linear-readout training. (c) The readout produces the task output, illustrated schematically for waveform transformation.}\label{fig:1}
\end{figure}

Motivated by these insights, we address this question using a skyrmion spring oscillator (SSO) as physical reservoirs. The SSO comprises two antiferromagnetically coupled ferromagnetic layers (i.e., synthetic antiferromagnet, SAF), which suppress the skyrmion Hall effect and enable stable, well controlled oscillations, as illustrated in Fig. 1(a) [\hyperlink{ref38}{38},\hyperlink{ref39}{39}]. Our prior work has shown that the SSO leverages the strongly nonlinear interaction between a skyrmion and device boundaries, yielding limit cycle bifurcation and oscillatory bistability---namely, a large-amplitude oscillation (LAO) mode and a small-amplitude oscillation (SAO) mode (see orange curve in Fig. 3(a)) [\hyperlink{ref40}{40}]. In addition, the skyrmion itself can exhibit intrinsic breathing motions [\hyperlink{ref41}{41}]. These characteristics make the SSO an ideal platform for investigating how motion-mode selection influences reservoir properties and task performance. By constructing an SSO-based physical reservoir computer, we show that selecting the translational LAO mode markedly enhances reservoir nonlinearity and yields ultra-low waveform-transformation errors, far outperforming the SAO mode and the translation-free breathing mode. Importantly, this advantage persists at 300 K. We further trace waveform-transformation to a highly nonlinear, boundary-induced force profile quantified in our system, explaining why amplitude-dependent translational motion boosts transformation accuracy. In contrast, the breathing mode, without core translation, is better suited for signal forecasting. Our results establish mode-selective PRC for task adaptation, yielding a direct, quantitative design rule linking mode selection to dynamical resources and task accuracy, and offer a practical route to low-power, edge-deployable intelligence with physics-grounded interpretability.

\section{Results}

Figure 1 summarizes how the two collective-motion classes enter the PRC workflow. The input \textit{u}(\textit{t}) excites translation through current drive or breathing through a perpendicular magnetic field (Supplementary Codes S1 and S2). The spatially resolved magnetization component \textit{m\textsubscript{x}}(\textit{r}, \textit{t}) is sampled to form the reservoir state matrix. A linear readout is then fitted to the target output while the simulated magnetic dynamics remain fixed (Supplementary Codes S3 and S4). Micromagnetic trajectories are generated with MuMax3 [\hyperlink{ref42}{42}], and reservoir-state construction and task processing follow the PRC\textit{py} workflow [\hyperlink{ref43}{43}]. We first compare motion-dependent computation at 0 K and then examine operation at 300 K. The two temperature studies use the distinct material and geometry parameter sets listed in Materials and Methods section.

\subsection{Results at 0 K}

\subsubsection{Nonlinear signal transformation at 0 K}

\begin{figure}[!htbp]
\centering
\includegraphics[width=\linewidth]{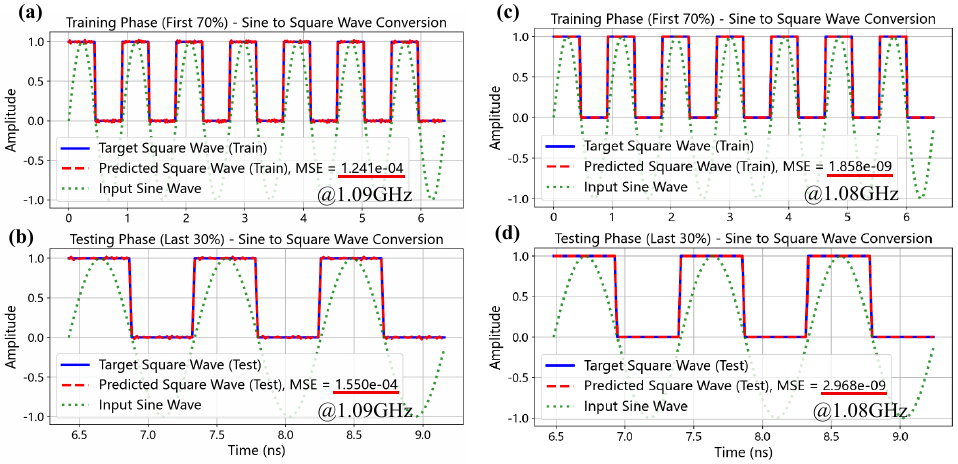}
\caption[]{Periodic sine-to-square waveform transformation in current-driven translational reservoirs at 0 K. (a, b) Training and testing at 1.09 GHz in the SAO branch. (c, d) Training and testing at 1.08 GHz in the LAO branch. The current-density amplitude is 1 \ensuremath{\times} 10\textsuperscript{11} A/m\textsuperscript{2} in both cases. The lower LAO error demonstrates a strong difference in the available nonlinear waveform representation.}\label{fig:2}
\end{figure}

Figure 2(a)--(d) shows the results of sine-to-square wave conversion using the SSO-based reservoir driven by an electric current (micromagnetic simulation using parameter set I, see Materials and Methods for details), which performance is quantified using the mean squared error (MSE, see Materials and Methods for explanation). A sinusoidal input with amplitude 1\ensuremath{\times}10\textsuperscript{11} A/m\textsuperscript{2} and frequency 1.09 GHz in SAO mode (Fig. 2(a) and (b); Supplementary Movie S1) already delivers low MSEs (\ensuremath{\sim}10\textsuperscript{\ensuremath{-}4}) and accurate waveform reproduction in both training and testing phases. Remarkably, a slight reduction in frequency to 1.08 GHz (LAO mode, Fig. 2(c) and (d); Supplementary Movie S2) leads to a dramatic improvement, with MSEs plunging to the 10\textsuperscript{\ensuremath{-}9} range. Although both the training and testing windows contain repeated periodic cycles, the LAO and SAO responses differ in transformation MSE by nearly five orders of magnitude. This comparison distinguishes their capacity in signal transformation under the stated protocol. A similar trend is observed for the sine-to-triangle wave transformation, as seen in Fig. S1 of Supplementary Materials. We also tested the sensitivity of sine-to-square conversion to spatial pooling and ridge regularization (Fig. S2), where LAO retains a lower testing MSE than SAO at all three additional pooling scales for ridge penalties of 10\textsuperscript{\ensuremath{-}9} and 10\textsuperscript{\ensuremath{-}6}.

\begin{figure}[!htbp]
\centering
\includegraphics[width=\linewidth]{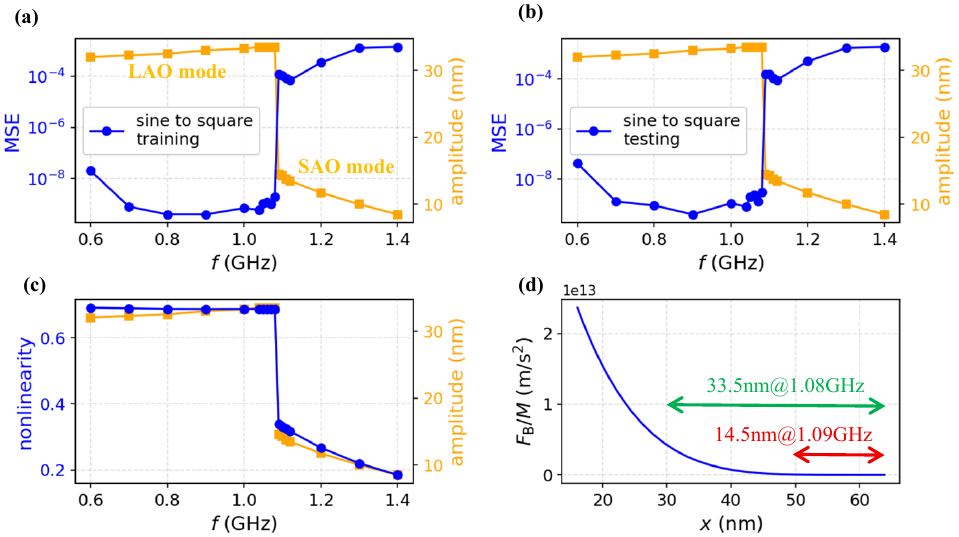}
\caption[]{Frequency dependence of sine-to-square transformation accuracy, reservoir nonlinearity, oscillation amplitude, and the boundary-induced force landscape in the skyrmion-spring-oscillator reservoir. (a, b) Training (a) and testing (b) mean squared error (blue) for sine-to-square conversion versus drive frequency \textit{f} at fixed current density amplitude \textit{j} = 1\ensuremath{\times}10\textsuperscript{11}A/m\textsuperscript{2}. (c) Reservoir nonlinearity (blue) versus \textit{f}; the oscillation amplitude (orange; data from our previous work [\hyperlink{ref40}{40}]) is overlaid in (a--c) to highlight frequency dependence. All curves exhibit a sharp change between 1.08 and 1.09 GHz. (d) Spatial profile of the boundary-induced force \textit{F}\textsubscript{B}/\textit{M} acting on the skyrmion along the \textit{x} direction, where \textit{M} is the effective skyrmion mass. Horizontal arrows indicate the steady-state oscillation amplitudes at 1.08 GHz (33.5 nm, large-amplitude oscillation) and 1.09 GHz (14.5 nm, small-amplitude oscillation).}\label{fig:3}
\end{figure}

To evaluate performance across a broader frequency range, we sweep the driving frequency at a fixed amplitude of 1\ensuremath{\times}10\textsuperscript{11}A/m\textsuperscript{2} and quantify MSEs. The blue curves in Fig. 3(a) and (b) summarize how the driving frequency influences sine-to-square waveform transformation training and testing accuracy in the SSO-based reservoir. The MSEs remain low in LAO mode over a broad range for \textit{f} \ensuremath{\leq} 1.08 GHz but rises sharply in SAO mode when the frequency exceeds 1.09 GHz, with the most pronounced accuracy drop occurring in the immediate vicinity of this transition. A similar pattern is observed for the sine-to-triangle wave conversion as seen in Fig. S3 of Supplementary Materials.

To further investigate, we calculate the nonlinearity of the reservoir by \textit{PRCpy} incorporating the method introduced by Jake Love and co-workers [\hyperlink{ref44}{44}], which is detailed in Supplementary Text S1 of the Supplementary Materials. Nonlinearity in a reservoir describes the degree to which its output response cannot be represented by a simple linear filter of the input. It enables the reservoir to project input signals into a high-dimensional, more linearly separable space, which is essential for approximating complex nonlinear mappings such as sine-to-square wave transformations [\hyperlink{ref4}{4},\hyperlink{ref24}{24},\hyperlink{ref44}{44}]. The nonlinearity curve shown in Fig. 3(c) also exhibits an abrupt change between 1.08 GHz and 1.09 GHz: it remains nearly constant for \textit{f} \ensuremath{\leq} 1.08 GHz, then drops steeply when \textit{f} increases beyond the transition.

To investigate the link between the nonlinearity of the SSO-based PRC and the physical motion of the skyrmion, we plot the frequency dependence of the skyrmion oscillation amplitude in Fig. 3(c) (also overlaid in the other panels, data from our previous work [\hyperlink{ref40}{40}]). This amplitude exhibits a sharp change between 1.08 GHz and 1.09 GHz, attributable to a limit-cycle bifurcation. The close similarity between the frequency dependence of nonlinearity and oscillation amplitude in Fig. 3(c), together with the correspondence between small MSEs in the LAO mode and relatively large errors in the SAO mode in Fig. 3(a) and (b), provides strong evidence for a direct relationship between reservoir nonlinearity, transformation performance and oscillation amplitude of different modes.

For further physical insight, we calculate the boundary-induced force acting on the skyrmion along the \textit{x}-direction. Normalized by the skyrmion effective mass \textit{M}, this force, shown in Fig. 3(d), exhibits a highly nonlinear dependence on the \textit{x}-coordinate of the skyrmion center, with the slope increasing dramatically as the center approaches the boundary at \textit{x} = 0 nm (and similarly near the boundary at \textit{x} = 128 nm, not shown). Details of the calculation are provided in Fig. S4 of the Supplementary Materials. The green and red arrows highlight the steady-state oscillation amplitudes corresponding to the two key frequencies: 33.5 nm at 1.08 GHz (LAO mode, green) and 14.5 nm at 1.09 GHz (SAO mode, red). It is evident that the 1.09 GHz motion remains in a more linear region of the force curve, whereas the 1.08 GHz motion penetrates into a much deeper nonlinear region. This difference in physical motion may help explain the transformation performance described above.

In addition to tuning the LAO/SAO regime through the drive frequency, transformation accuracy can be adjusted through the current density. At 1.2 GHz, the testing MSE has an optimum near 2 \ensuremath{\times} 10\textsuperscript{11} A/m\textsuperscript{2} and increases at larger currents even though the orbit continues to expand. Additional diagnostics show that cycle-to-cycle reproducibility and coherent odd-harmonic amplitudes also affect conversion accuracy, see Fig. S5 in Supplementary Materials for details.

\begin{figure}[!htbp]
\centering
\includegraphics[width=\linewidth]{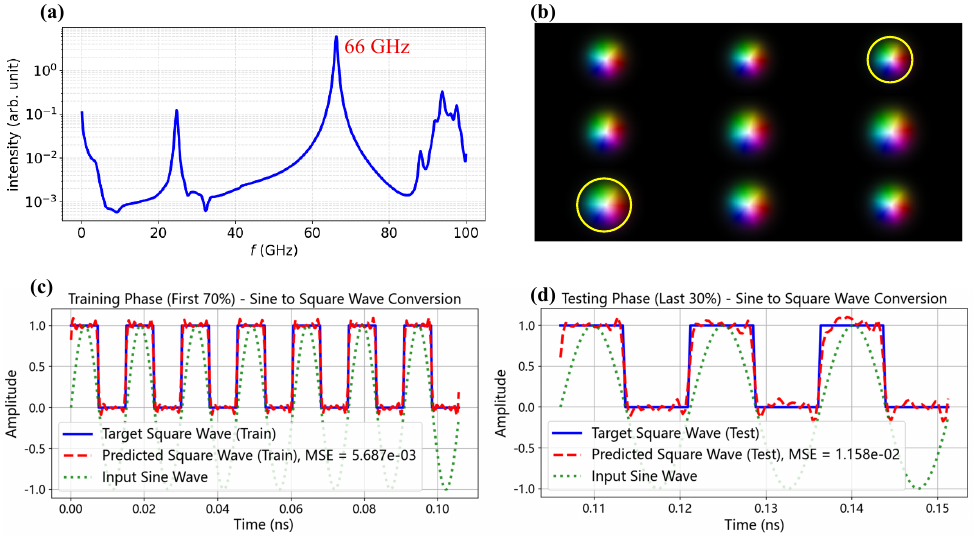}
\caption[]{Physical reservoir computing (PRC) based on the breathing mode. (a) Frequency spectrum of the skyrmion spring oscillator (SSO) under a perpendicular magnetic field \textit{B}\textsubscript{\textit{z }}= 0.1\,sinc(2\ensuremath{\pi}\ensuremath{\times}100\ensuremath{\times}10\textsuperscript{9}\textit{t}) T. The 66 GHz peak corresponds to the skyrmion breathing mode. (b) Snapshots over one oscillation period of this breathing mode, sampled at nine equally spaced time points. Only the central quarter of the simulation area is shown for clarity. Yellow circles indicate breathing motion of the skyrmion. (c, d) Sine-to-square wave conversion task performed by a PRC driven by this breathing mode, with a perpendicular magnetic field \textit{B}\textsubscript{\textit{z}} = 0.02 sin(2\ensuremath{\pi}\textit{ft}) T at \textit{f} = 66 GHz applied to the SSO. Because the skyrmion core remains stationary and the nonlinear effective force is not exploited, the task performance is significantly worse than that of the current-driven PRC.}\label{fig:4}
\end{figure}

To further substantiate our conclusions, we examine the performance of the SSO-based PRC when operated in a magnetic-field-driven skyrmion eigenmode.\textbf{ }Figure 4(a) shows the frequency spectrum of the SSO under a perpendicular magnetic field \textit{B}\textsubscript{\textit{z }}= 0.1\,sinc(2\ensuremath{\pi}\ensuremath{\times}100\ensuremath{\times}10\textsuperscript{9}\textit{t}) T, where the pronounced peak at 66 GHz corresponds to the breathing mode of the skyrmion [\hyperlink{ref45}{45},\hyperlink{ref46}{46}]. This mode, illustrated in Fig. 4(b), is visualized through nine equally spaced snapshots over one oscillation period, with only the central quarter of the simulation area displayed for clarity. The two yellow circles highlight breathing motion of the skyrmion. Breathing motion causes no displacement of the skyrmion center; therefore, a PRC based on this breathing mode is expected to perform poorly in signal transformation tasks, as it scarcely exploits the nonlinear effective force discussed above.

We drive the SSO at 66 GHz with \textit{B}\textsubscript{\textit{z}} = 0.02 sin(2\ensuremath{\pi}\textit{ft}) T and apply the same sine-to-square transformation task to the breathing response. Figure 4(c) and (d) show substantially larger errors than the translational results. This ordering is consistent with the limited sampling of the nonlinear boundary force when the center remains stationary. It supports a role for boundary-coupled translational motion in this waveform representation, although the comparison also changes the drive channel and frequency and does not isolate a unique causal contribution of the boundary force.

As a further control, we evaluated a skyrmion-free SAF as a PRC on the sine-to-square transformation. As expected, its performance was markedly inferior to the LAO- and SAO-based PRC and comparable to the non-translational breathing mode, consistent with the absence of translational, boundary force--driven nonlinearity. Detailed results are provided in Fig. S6 of the Supplementary Materials.

\subsubsection{Mackey--Glass time-series prediction at 0 K}

We next consider Mackey--Glass (MG) forecasting, which requires both temporal information and nonlinear processing [\hyperlink{ref47}{47},\hyperlink{ref48}{48}]. In the supplied MG protocol, the target is shifted by ten sampled points; with an MG sampling interval of 0.2, this corresponds to two MG time units. The input modulates the drive amplitude for current-driven translation at 1.0 and 1.5 GHz and field-driven breathing at 66 GHz (Supplementary Code S2).

As depicted in Figure 5, for the current-driven LAO mode at \textit{f}\,=\,1\,GHz (amplitude \textit{A}\textsubscript{o}\,\ensuremath{\approx}\,34\,nm; trajectory in Fig.\,5(a)), the reservoir attains training/testing MSEs of 3.439\ensuremath{\times}10\textsuperscript{--4}/9.136\ensuremath{\times}10\textsuperscript{--3} (Fig. 5(b) and (c)). Switching to the SAO mode at \textit{f}\,=\,1.5\,GHz (\textit{A}\textsubscript{o}\,\ensuremath{\approx}\,9\,nm; Fig. 5(d)) improves much: 7.415\ensuremath{\times}10\textsuperscript{--5} (train) and 1.576\ensuremath{\times}10\textsuperscript{--3} (test) (Fig. 5(e) and (f)). Operating the field-driven breathing mode at \textit{f}\,=\,66\,GHz (stationary core) yields even better results: 4.338\ensuremath{\times}10\textsuperscript{--5} (train) and 8.915\ensuremath{\times}10\textsuperscript{--4} (test) (Fig. 5(g) and (h)).

The observed ordering is opposite to that of the periodic transformation task: breathing gives the lowest forecasting error, followed by SAO and LAO. This reversal shows that the response most effective for waveform transformation is not necessarily the most effective for forecasting, consistent with task-dependent use of nonlinear response and temporal retention [\hyperlink{ref24}{24},\hyperlink{ref44}{44}].

In Figure 5, the MG-predictions use identical signal injection amplitudes and sampling periods across the three modes to enable a fair comparison. Importantly, by tuning the drive-field amplitude, the signal injection amplitude, and the per-signal sampling period, the MG prediction error of the breathing mode can be reduced by at least one additional order of magnitude; see Fig. S7 in Supplementary Materials for details.

We further compare short-term memory (STM) and low-order information processing capacity (IPC) at the three operating points (Fig. S8 and Supplementary Text S3 in Supplementary Materials). The screened STM capacities are 1.74, 1.45, and 44.79 at 1.0, 1.5, and 66 GHz, respectively. The corresponding first-, second-, and third-degree IPC sums are (2.701, 2.450, 1.767), (2.442, 1.699, 0.879) and (45.773, 2.391, 0). The 1.0 GHz response has higher tested second- and third-degree capacities than the 1.5 GHz response, whereas the 66 GHz response is dominated by linear memory. This contrast is consistent with the task ordering discussed above.

\begin{figure}[!htbp]
\centering
\includegraphics[width=\linewidth]{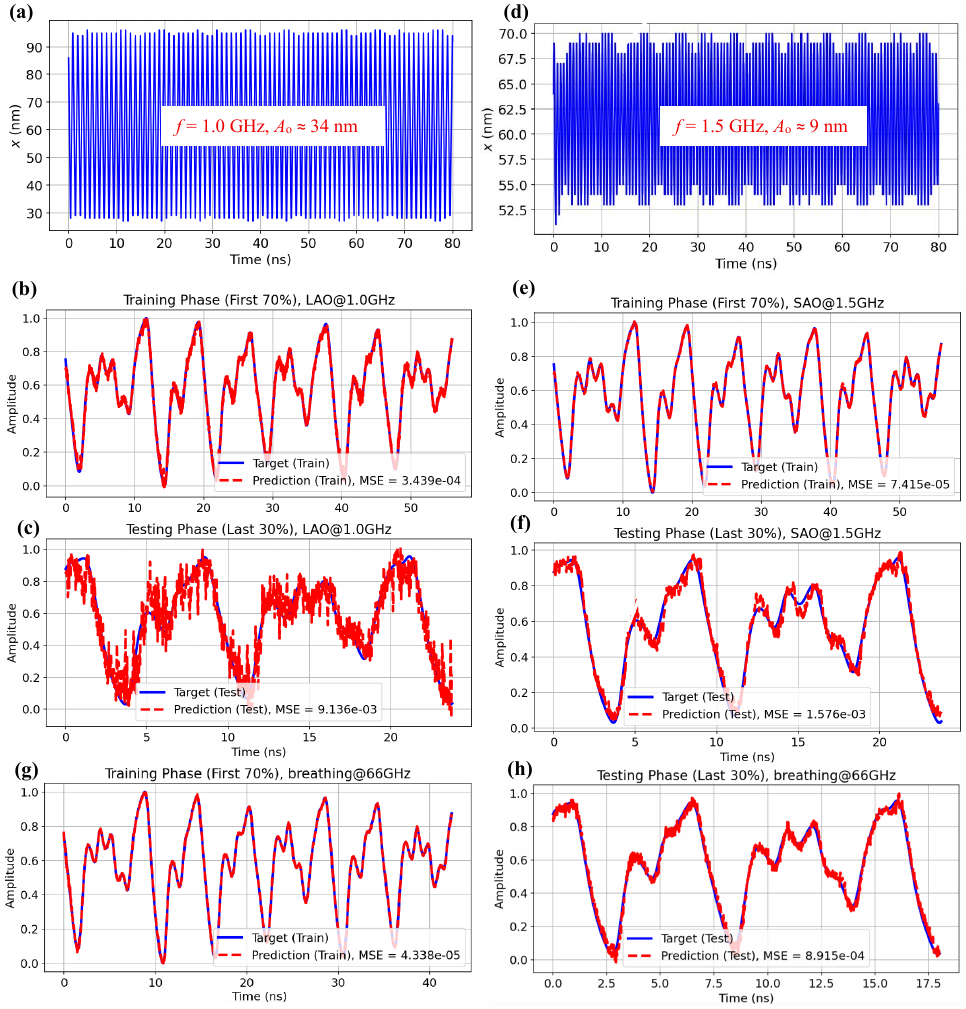}
\caption[]{Mode dependence of Mackey--Glass (MG) timeseries prediction in the skyrmion spring oscillator-based physical reservoir. (a) Skyrmion-center trajectory for the large-amplitude oscillation (LAO) mode under current drive at \textit{f}\,=\,1\,GHz with MG signal modulation (amplitude \textit{A}\textsubscript{o}\,\ensuremath{\approx}\,34\,nm). (b, c) MG prediction (ten samples ahead, equivalent to two MG time units) in the LAO mode: training and testing results with MSEs of 3.439\ensuremath{\times}10\textsuperscript{\ensuremath{-}4} and 9.136\ensuremath{\times}10\textsuperscript{\ensuremath{-}3}, respectively. (d) Skyrmion-center trajectory for the small-amplitude oscillation (SAO) mode at \textit{f}\,=\,1.5\,GHz with MG signal modulation (\textit{A}\textsubscript{o}\,\ensuremath{\approx}\,9\,nm). (e, f) MG prediction in the SAO state: training and testing MSEs of 7.415\ensuremath{\times}10\textsuperscript{\ensuremath{-}5} and 1.576\ensuremath{\times}10\textsuperscript{\ensuremath{-}3}. (g, h) Field-driven breathing mode at \textit{f}\,=\,66\,GHz (stationary core): training and testing MSEs of 4.338\ensuremath{\times}10\textsuperscript{\ensuremath{-}5} and 8.915\ensuremath{\times}10\textsuperscript{\ensuremath{-}4}. The MG signal is applied via amplitude modulation of the drive.}\label{fig:5}
\end{figure}

\clearpage
\subsection{Results at 300 K}

Thermal effects are incorporated through the stochastic Landau--Lifshitz--Gilbert (sLLG) equation,

\begin{equation}
\frac{\mathrm d\boldsymbol{m}}{\mathrm dt}=-\gamma\boldsymbol{m}\times\left(\boldsymbol{H}_{\mathrm{eff}}+\boldsymbol{H}_{\mathrm{th}}\right)+\alpha\boldsymbol{m}\times\frac{\mathrm d\boldsymbol{m}}{\mathrm dt},\label{eq:1}
\end{equation}

where the thermal field satisfies $\langle\boldsymbol{H}_{\mathrm{th}}\rangle=0$ and

\begin{equation}
\left\langle H_{\mathrm{th},i}(\boldsymbol{r},t)\,H_{\mathrm{th},j}(\boldsymbol{r}^{\prime},t^{\prime})\right\rangle=\frac{2\alpha k_{\mathrm{B}}T}{\gamma\mu_{0}M_{\mathrm{s}}V}\delta_{ij}\,\delta(\boldsymbol{r}-\boldsymbol{r}^{\prime})\,\delta(t-t^{\prime}),\label{eq:2}
\end{equation}

where~\textit{i, j}~denote Cartesian components (\textit{x}, \textit{y}, \textit{z}).

Thus, the noise strength scales with \textit{\ensuremath{\alpha}T}/\textit{M}\textsubscript{S}\textit{V}. To mitigate thermal perturbations at room temperature, we employ parameter set II with a 6 \ensuremath{\times} 6 \ensuremath{\times} 2 nm\textsuperscript{3} cell size, which has a lateral spacing below the magnetostatic exchange length (12.2 nm), the anisotropy exchange length (8.1--8.5 nm), and the DMI length (20 nm). These scales and the multi-cell textures in Fig. S9 provide a spatial-resolution check. Because DMI-induced edge canting contributes to confinement [\hyperlink{ref49}{49}], coarse discretization can modify the edge texture and boundary force; numerical pinning may then shift oscillation amplitudes, resonance frequencies, and branch-transition thresholds. For application-oriented operation, we further adopt a relatively large Gilbert damping (\textit{\ensuremath{\alpha}} = 0.02) in parameter set II, although a larger \textit{\ensuremath{\alpha}} increases the thermal-noise amplitude in the sLLG formalism. Full simulation parameters are summarized in the Materials and Methods section.

\subsubsection{Nonlinear signal transformation at 300 K}

\begin{figure}[!htbp]
\centering
\includegraphics[width=\linewidth]{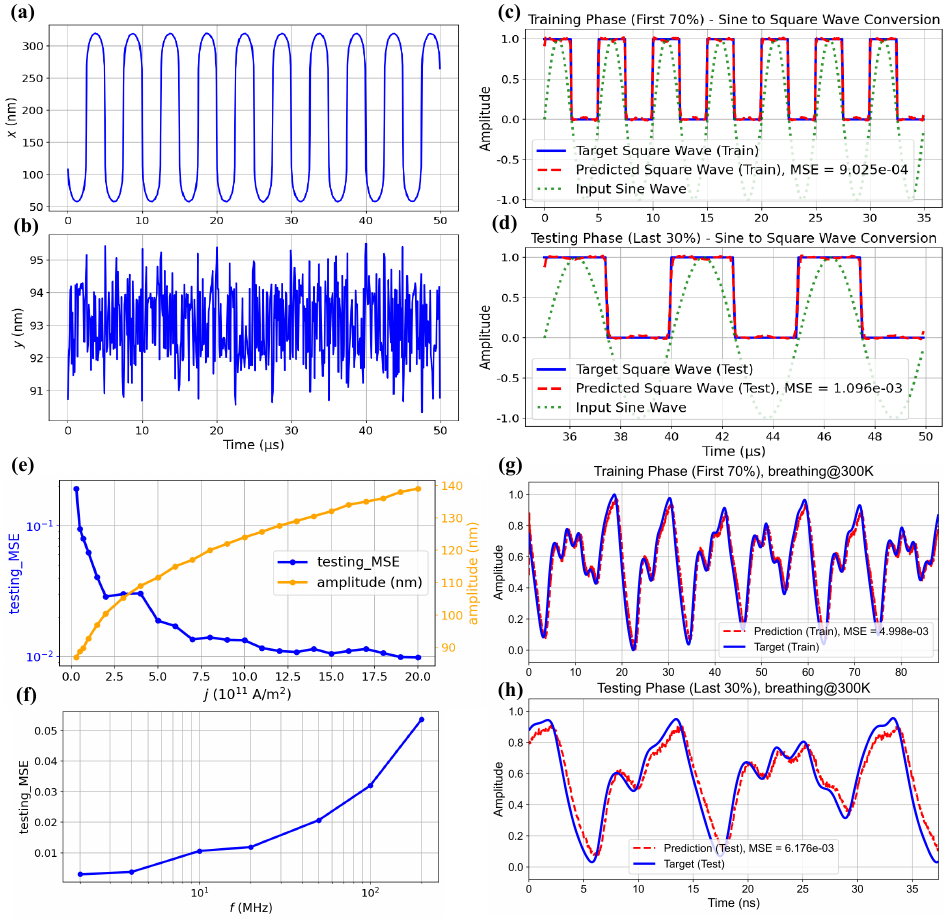}
\caption[]{Neuromorphic signal processing with a thermal skyrmion-spring oscillator (SSO) at 300 K. All simulations are performed for a synthetic antiferromagnetic SSO of size 384 \ensuremath{\times} 192 \ensuremath{\times} 4 nm\textsuperscript{3} with cell size 6 \ensuremath{\times} 6 \ensuremath{\times} 2 nm\textsuperscript{3}. (a) Time trace of the skyrmion center along the track, \textit{x}(\textit{t}), obtained by averaging 200 consecutive snapshots to suppress thermal noise, for a sinusoidal current drive with \textit{f} = 0.2 MHz and current density \textit{j} = 1.5 \ensuremath{\times} 10\textsuperscript{12} A/m\textsuperscript{2}. (b) Corresponding transverse \textit{y} coordinate, which remains tightly confined and fluctuates within approximately one cell size (6 nm). (c, d) Representative results of the sine-to-square-wave conversion task based on the SSO at \textit{f }= 0.2 MHz and \textit{j} = 1.5 \ensuremath{\times} 10\textsuperscript{12} A/m\textsuperscript{2}: (c) training on the first 70\% of the time series and (d) testing on the remaining 30\%. In this task, 200 consecutive magnetization snapshots are averaged before feeding the downsampled signal into the PRC\textit{py} reservoir-computing pipeline to suppress thermal noise. (e) Dependence of the SSO oscillation amplitude and the testing MSE for the sine-to-square conversion task on the applied current density at \textit{f} = 10 MHz. (f) Dependence of the testing MSE on the driving frequency at fixed \textit{j} = 1.8 \ensuremath{\times} 10\textsuperscript{12} A/m\textsuperscript{2}. (g, h) Ensemble-averaged Mackey--Glass prediction with the breathing mode at 31.8 GHz, a base field amplitude of 220 mT and modulation depth \textit{\ensuremath{\epsilon}} = 0.6. A prescribed 36 \ensuremath{\times} 36 nm\textsuperscript{2} central anisotropy patch confines the skyrmion. The layer-0 \textit{m}\textsubscript{\textit{x}} states from 128 independent thermal seeds are averaged at aligned symbol and spatial-cell indices before fitting one readout.}\label{fig:6}
\end{figure}

Figure 6(a) and (b) show the thermally driven dynamics of the skyrmion center under a low-frequency current with frequency \textit{f} = 0.2 MHz and current density \textit{j} = 1.5 \ensuremath{\times} 10\textsuperscript{12} A/m\textsuperscript{2}. To suppress thermal noise, 200 consecutive snapshots of the simulation box are averaged when constructing the trajectories. The longitudinal coordinate \textit{x}(\textit{t}) exhibits a strongly nonlinear oscillation between two positions separated by approximately 300 nm, with long residence times on each plateau and rapid transitions between them (Fig. 6(a)). This stick--slip--like motion is consistent with relaxation oscillator: the spin-transfer torque drives the skyrmion toward the boundary, analogous to a charging process, whereas the return toward the center corresponds to the relaxation phase. Similar relaxation-oscillator behavior is well known in electronic and mechanical systems and underpins their utility in waveform-generation and synchronization applications [\hyperlink{ref50}{50}]. In contrast, the transverse coordinate \textit{y}(\textit{t}) remains narrowly distributed around its mean value and only shows small fluctuations within one cell size (6 nm, Fig. 6(b)).

We first use the SSO at 300 K for sine-to-square-wave conversion with a sinusoidal current at \textit{f} = 0.2 MHz and \textit{j} = 1.5 \ensuremath{\times} 10\textsuperscript{12} A/m\textsuperscript{2}. Before readout fitting, 200 consecutive magnetization snapshots are averaged for each reservoir state. This equal-weight average models signal integration over a detector's finite response time. Here it corresponds to a 100 ns observation window, or 2\% of the drive period, and attenuates fast thermal fluctuations while preserving the slower waveform contrast. The predicted square wave closely follows the target in both the training and testing segments (Fig. 6(c) and (d)), with a testing MSE below 1.1 \ensuremath{\times} 10\textsuperscript{\ensuremath{-}3}. On the contrary, using only the 100th frame of each original 200-frame window increases the testing MSE to 7.4 \ensuremath{\times} 10\textsuperscript{\ensuremath{-}3}.

Figure 6(e) shows that the oscillation amplitude increases and the testing error decreases with current density at a fixed frequency of 10 MHz. The smooth response differs from the sharp low-damping frequency cutoff in Fig. 3. In the controlled 0 K comparison of Ref. [\hyperlink{ref40}{40}], increasing \textit{\ensuremath{\alpha}} from 0.005 to 0.01 broadens the amplitude transition, while \textit{\ensuremath{\alpha}} = 0.02 largely replaces the sharp cutoff with a smooth decrease. Increased damping strengthens the velocity-dependent dissipation and changes the balance between drive, dissipation, and the nonlinear boundary force. The present 300 K scan also follows a different path: it varies current at 10 MHz, while the waveform example operates at 0.2 MHz, both far below the approximately 0.81 GHz transition obtained for parameter set II at 0 K and \textit{\ensuremath{\alpha}} = 0.005 (Fig. S10). The smooth room-temperature curves are therefore consistent with the higher damping and the low-frequency protocol.

In addition to oscillation amplitude, dynamical stability---i.e., the effective noise level---has a pronounced impact on testing performance. At \textit{f} = 10 MHz and \textit{j} = 2.0 \ensuremath{\times} 10\textsuperscript{12} A/m\textsuperscript{2}, constructing the reservoir state from instantaneous (non-integrated) snapshots leaves substantial thermal jitter in the relaxation-type trajectory and degrades generalization, increasing the testing MSE to 2.6 \ensuremath{\times} 10\textsuperscript{-2}. Defining the reservoir state over a finite observation window---implemented here by averaging 200 snapshots---suppresses fast thermal fluctuations while preserving the underlying switching dynamics, reducing the testing MSE to 9.8 \ensuremath{\times} 10\textsuperscript{-3} (Fig. S11 in the Supplementary Materials). A complementary trend is seen at fixed \textit{f} = 10 MHz across several current densities: even with the same time-integrated readout, plateau jitter is larger at smaller \textit{j} and is progressively suppressed as \textit{j} increases, indicating a systematic improvement of the effective SNR with driving strength (Fig. S12 in the Supplementary Materials), consistent with the reduced testing MSE at larger \textit{j} (Fig. 6(e)). Together, these results show that accurate transformation under strong thermal agitation requires not only sufficiently large oscillation amplitude but also a sufficiently high effective SNR. Practically, this implies that the experimentally accessible reservoir state should be obtained over an integration window that is long enough to filter fast thermal jitter (i.e., not an overly short readout window), yet short enough to preserve the informative relaxation-type switching dynamics.

Figure 6(f) further shows the frequency dependence of the conversion performance at a fixed current density \textit{j} = 1.8 \ensuremath{\times} 10\textsuperscript{12} A/m\textsuperscript{2}. The testing MSE increases with increasing frequency. Beyond the effect of noise, this trend can be rationalized by the relaxation-type character of the oscillation: at lower driving frequencies, the skyrmion spends a larger fraction of each period in the strongly nonlinear, boundary-interacting regime (quasi-stable plateau states in Fig. 6(a)), which enriches the nonlinear reservoir states and improves the sine-to-square-wave transformation. As the frequency increases, the residence fraction in this high-nonlinearity regime is reduced, thereby degrading the conversion accuracy. See Fig. S13 in the Supplementary Materials for details.

\subsubsection{Mackey--Glass time-series prediction at 300 K}

For the 300 K MG task, we excite breathing at 31.8 GHz using an out-of-plane field with a base amplitude of 220 mT and amplitude-modulation depth \textit{\ensuremath{\epsilon}} = 0.6. A central 36 \ensuremath{\times} 36 nm\textsuperscript{2} anisotropy patch in both layers raises \textit{K}\textsubscript{u} from 2.1 \ensuremath{\times} 10\textsuperscript{5} to 2.3 \ensuremath{\times} 10\textsuperscript{5} J/m\textsuperscript{3} to confine the skyrmion and reduce drift. The simulation imposes this anisotropy profile; voltage-controlled magnetic anisotropy offers a possible physical implementation [\hyperlink{ref51}{51}]. Figure 6(g) and (h) use 128 independent thermal seeds driven by the same 4000-symbol input. At each aligned symbol and spatial cell, the layer-0 \textit{m\textsubscript{x}} values are averaged over all 128 realizations before construction of the final reservoir matrix and fitting of a single readout. With a target offset of ten samples, equivalent to two MG time units, the training and testing MSEs are 5.00 \ensuremath{\times} 10\textsuperscript{-3} and 6.18 \ensuremath{\times} 10\textsuperscript{-3}, respectively. For comparison, fitting a separate readout to each of the 128 individual thermal realizations gives a mean testing MSE of 0.017, a median of 0.014, and a range of 0.012--0.095. Experimental access to this repeated-input response would require replaying the same input history from comparable initial conditions or driving parallel, sufficiently matched devices with the same input. These alternatives require additional acquisition time or device area, respectively.

In addition to the SSO, we also investigate PRC based on a domain-wall spring oscillator (DWSO) at 0 K, which likewise exhibits distinct mode-selective behavior. See Fig. S14 in Supplementary Materials for details.

\section{Conclusion}

In summary, we use the collective motions of a skyrmion spring oscillator for task-adaptive physical reservoir computing. Large-amplitude oscillation (LAO), small-amplitude oscillation (SAO), and breathing provide distinct computational responses. LAO samples the strongly nonlinear boundary-force region and yields the lowest periodic waveform-transformation errors among the three modes, whereas breathing yields lower MG forecasting errors. At 300 K, temporal averaging supports waveform transformation with a testing MSE below 1.1 \ensuremath{\times} 10\textsuperscript{-3}, while averaging the magnetization states over 128 independent thermal realizations yields a breathing-mode testing MSE of 6.176 \ensuremath{\times} 10\textsuperscript{-3} for MG prediction at a horizon of two MG time units.

An advantage of this collective-mode selection is its physical interpretability. The LAO, SAO, and breathing regimes connect the high-dimensional magnetization states to identifiable collective motions of the skyrmion pair. The trajectory and boundary-force profile help explain the enhanced nonlinearity of the LAO branch, while the breathing response provides a distinct dynamical regime for temporal forecasting. This correspondence supports task-adaptive PRC by relating the choice of collective motion to the computational requirements of each task. The excitation channel, drive frequency, and drive amplitude provide physical controls for selecting these responses.

\section{Materials and methods}

\subsection{Micromagnetic simulation}

Micromagnetic simulations were conducted using mumax3 [\hyperlink{ref42}{42}]. The device comprises two antiferromagnetically coupled ferromagnetic sublayers to suppress the skyrmion Hall effect [\hyperlink{ref39}{39}].

For parameter set I (0 K), we used a 0.5 \ensuremath{\times} 0.5 \ensuremath{\times} 0.5 nm\textsuperscript{3} mesh and a 128 \ensuremath{\times} 64 \ensuremath{\times} 1 nm\textsuperscript{3} box. The parameters employed in these simulations included: a saturation magnetization \textit{M}\textsubscript{s} = 5.8 \ensuremath{\times} 10\textsuperscript{5} A/m, an exchange constant \textit{A}\textsubscript{ex} = 15 pJ/m, a surface Dzyaloshinskii-Moriya interaction (DMI) constant \textit{D} = 3 mJ/m\textsuperscript{2}, exchange coupling between two ferromagnetic sublayers RKKY = -0.4 mJ/m\textsuperscript{2}, a spin polarization of current density \textit{P} = 0.6, Gilbert damping factor \textit{\ensuremath{\alpha}} = 0.005, a perpendicular anisotropy constant \textit{K}\textsubscript{u} = 8 \ensuremath{\times} 10\textsuperscript{5} J/m\textsuperscript{3}, and a nonadiabatic coefficient \textit{\ensuremath{\beta}} = 0.2 [\hyperlink{ref45}{45},\hyperlink{ref46}{46}]. The supplementary STM/IPC diagnostics use the same material parameters and box with 2 \ensuremath{\times} 2 \ensuremath{\times} 0.5 nm\textsuperscript{3} cells to limit simulation time; their protocol is specified in Supplementary Text S3.

For parameter set II (300 K), we used a 6 \ensuremath{\times} 6 \ensuremath{\times} 2 nm\textsuperscript{3} mesh and a 384 \ensuremath{\times} 192 \ensuremath{\times} 4 nm\textsuperscript{3} box. The parameters were \textit{M}\textsubscript{s} = 4 \ensuremath{\times} 10\textsuperscript{5} A/m, \textit{A}\textsubscript{ex} = 15 pJ/m, \textit{D} = 1.5 mJ/m\textsuperscript{2}, \ensuremath{\alpha} = 0.02, \textit{K}\textsubscript{u} = 2.1 \ensuremath{\times} 10\textsuperscript{5} J/m\textsuperscript{3} (2.3 \ensuremath{\times} 10\textsuperscript{5} J/m\textsuperscript{3} for VCMA patch), and RKKY = -1 mJ/m\textsuperscript{2}. All other parameters were identical to those in parameter set I.

See Supplementary Code S1 and S2 for details.

\subsection{Physical reservoir computing}

Reservoir states were constructed from the sampled magnetization using the PRCpy workflow [\hyperlink{ref43}{43}], and a ridge-regression readout was fitted. For Fig. 2, the layer-0 \textit{m}\textsubscript{\textit{x}} maps on the 256 \ensuremath{\times} 128 grid are averaged over 4 \ensuremath{\times} 4 spatial blocks, giving 2048 features per sample; the additional pooling and regularization controls are shown in Fig. S2. STM/IPC diagnostics use validation-selected ridge penalties, as described in Supplementary Text S3. Waveform datasets contain \textit{N} = 500 samples with a chronological 70\%/30\% division. In the noiseless periodic tasks, both windows repeat the same cycles and the split is used for mode-resolved reproduction tests. The ridge parameter is 1 \ensuremath{\times} 10\textsuperscript{-9} for the 0 K waveform and MG tasks, 50 for 300 K waveform conversion, and 100 for the 300 K MG result. For Fig. 6(g),(h), the MG record contains \textit{N} = 4000 symbols. A ten-sample target offset at \textit{\ensuremath{\Delta}t}\textsubscript{MG} = 0.2 defines a horizon of two MG time units: states with indices 0--2799 are fitted to targets 10--2809, and states 2800--3989 are tested against targets 2810--3999, giving 2800 training and 1190 testing pairs. The horizon removes the final ten unpaired states. Task performance is quantified by the mean squared error (MSE), defined as

\begin{equation}
\mathrm{MSE}=\frac{1}{N}\sum\left(y_i-\hat{y}_i\right)^2,\label{eq:3}
\end{equation}

where \textit{y}\textsubscript{\textit{i}} and $\hat{y}_{i}$ denote the normalized target and predicted outputs, respectively. Reservoir construction and data alignment follow the PRCpy workflow; the ensemble-averaged readout analysis uses Ridge regression with the settings specified here.

For Fig. 6(g), (h), the simulation uses 50 drive cycles of warm-up, one drive cycle per MG symbol and one fixed-phase sample per symbol. Each of the 128 thermal seeds supplies a 4000 \ensuremath{\times} 2048 matrix of layer-0 m\textsubscript{x} values on the 64 \ensuremath{\times} 32 grid. The matrices are aligned by symbol and spatial-cell indices and averaged elementwise before readout fitting. No spatial pooling, reservoir-feature normalization or additional synthetic noise is applied in this analysis. The same 128-seed average is used for both training and testing, with the chronological target indices given above; no seed subset is selected for testing performance. The 200-snapshot temporal average used for waveform conversion is a separate procedure.

See Supplementary Code S3 and S4 for details.

\section*{Acknowledgments}

\noindent\textbf{Personal Acknowledgements.} Shizhu Qiao gratefully acknowledges valuable discussions with Dr. Harry Youel from University College London.

\noindent\textbf{Funding.} This work was financially supported by the National Key Research and Development Program of China (Grant No. 2023YFA1406604), National Natural Science Foundation of China (Grant No. 12334006), Fundamental Research Program of Shanxi Province (Grant No. 202303021212268, 202403021222339 and 202403021222342), Science and Technology Innovation Program of Higher Education Institute in Shanxi Province (Grant No. 2021L501 and 2024L343).

\end{document}